\documentclass[lettersize,journal]{IEEEtran}
\usepackage{amsmath,amsfonts}
\usepackage{algorithmic}
\usepackage{algorithm}
\usepackage{array}
\usepackage[caption=false,font=normalsize,labelfont=sf,textfont=sf]{subfig}
\usepackage{textcomp}
\usepackage{stfloats}
\usepackage{url}
\usepackage{verbatim}
\usepackage{graphicx}
\usepackage{cite}

\graphicspath{{figures/}{pictures/}{images/}{./}} 
\newcommand{\conAA}{{\textbf{AA}}}
\newcommand{\conHH}{{\textbf{HH}}}
\newcommand{\conAH}{{\textit{AH}}}
\newcommand{\conHA}{{\textit{HA}}}
\usepackage{colortbl}

\usepackage{subfig}
\usepackage{booktabs}

\usepackage{graphicx}
\usepackage{etoolbox}
\usepackage{caption}

\begin{document}

\title{AsymmAR: Effects of Asymmetric Augmented Reality \textcolor{black}{Access} in Co-located Collaboration}


\author{Michael Anderson, Rajas Kejriwal, Nelusa Pathmanathan, Kuno Kurzhals, and Alexander Plopski

\thanks{Manuscript received June 4, 2026.}%
\thanks{Michael Anderson, Rajas Kejriwal, and Alexander Plopski are with the Institute of Visual Computing (IVC), Graz University of Technology, 8010 Graz, Austria (e-mail:
michael.anderson@tugraz.at; rajas.kejriwal@student.tugraz.at, alexander.plopski@tugraz.at)} %
\thanks{Nelusa Pathmanathan and Kuno Kurzhals are with the Visualization Research
Center (VISUS), University of Stuttgart, 70174 Stuttgart, Germany (e-mail:
nelusa.pathmanathan@visus.uni-stuttgart.de; kuno.kurzhals@visus.uni-stuttgart.de).}%
}

\markboth{IEEE TRANSACTIONS ON VISUALIZATION AND COMPUTER GRAPHICS,  VOL. XX, NO. XX, XX}%
{Anderson \MakeLowercase{\textit{et al.}}: AsymmAR: Effects of Asymmetric Augmented Reality \textcolor{black}{Access} in Co-located Collaboration}


\maketitle

\begin{abstract}
Collaboration is a key application of augmented reality (AR) systems and has been extensively explored for both remote and co-located contexts. Especially in co-located collaboration, embedding information into the environment through AR can improve communication and efficiency. These benefits have been found in symmetric scenarios where everyone had access to AR. Asymmetric collaboration, where the access to AR content is limited, presents unique challenges arising from unequal access to information not present in symmetric scenarios. Nonetheless, this situation remains underexplored, and the impact of AR on communication, role definitions, and teamwork is unclear.

To understand the effects of asymmetrical access to AR content, we conducted a user study with 24 participants solving tangram puzzles in pairs. Participants had to solve the task either with access to an AR outline of the puzzle shown on an optical see-through display (HoloLens 2) or only the outline on a poster on the wall. Participants solved the task in a symmetrical condition (both having no access to AR or both having access to AR) or an asymmetrical condition (only 1 partner having access to AR). Our findings show that AR always improved how fast participants assembled the puzzle, even in asymmetrical conditions. Additionally, access to AR overlays significantly affected communication, gaze behavior, and engagement of the participants, highlighting challenges that must be overcome to support smooth collaborations in asymmetric constellations.
\end{abstract}


\section{Introduction}

\begin{figure*}
  \centering
  \includegraphics[width=\linewidth]{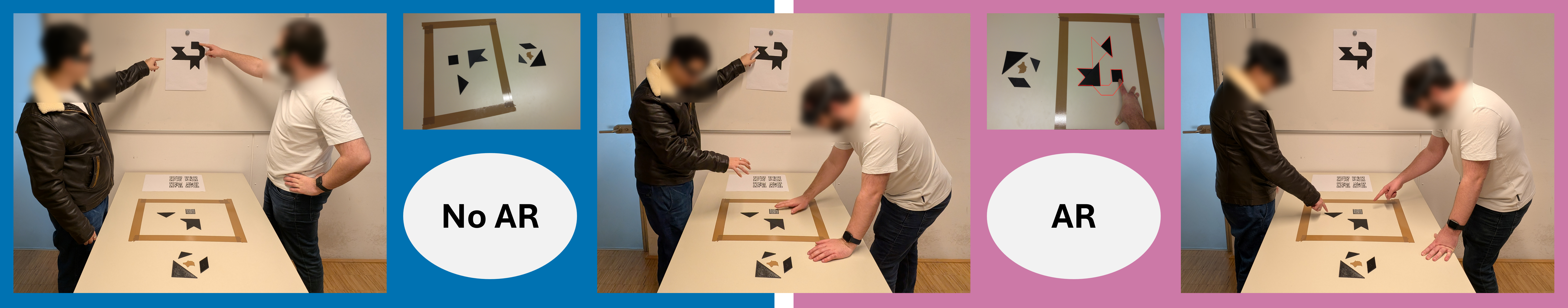}
  \caption{Asymmetric co-located collaboration can cause participants without augmented reality (AR) access to feel frustrated and excluded, while their partners focus solely on the augmented content, thereby hindering collaboration (middle). In contrast to symmetric scenarios, where both collaborators have equal access to information, either both having access (right) or neither having access (left). We investigated the effect of asymmetric AR instruction usage on co-located collaboration in a user study comparing four conditions: symmetric no AR access (\conAA{}), symmetric AR access (\conHH{}), and asymmetric access with one participant without AR while their partner had access (\conAH{}, \conHA{}).}
  \label{fig:teaser}
\end{figure*}

\IEEEPARstart{C}{ollaboration} is seen as a potential application for widespread adoption of Augmented Reality (AR) with proven benefits in remote~\cite{BaiGazeGestureSharing,  Sereno2022CollaborativeWorkARSurvey, Wang2025Survey, YuAvatarTelepresence} as well as co-located~\cite{FangCo2iAR, GutwinWorkspaceAwareness} scenarios. Sharing information through AR allows users to better communicate and to see information close to the working area, reducing the overhead and the need to distribute their attention. AR can also be support communication and task planning by visualizing cues about the partner's focus~\cite{BaiGazeGestureSharing, Piumsboon2019, Plopski22}.

Effects of AR on collaboration have been studied primarily in symmetrical situations where both partners had access to the additional information. In practice, however, access to AR instructions may be uneven due to device availability, cost constraints, task roles, social reservations, or deliberate design decisions. This has been shown to create engagement barriers that can be overcome through displays, mobile devices, or projectors that share the virtual world with the observer~\cite{HartmanAAR20, JansenShARe}. However, such solutions require a specifically prepared workspace, require users to hold a separate device, or limit the user's mobility. Effects of asymmetric access to information in AR have been explored within the concept of pervasive AR~\cite{GruberTowards16}, showing reduced social connection and changes to nonverbal behavior between users \cite{MillerSocialInteraction, Pathmanathan24, perera2025don}, as well as changes to attention and awareness of shared space in co‑located scenarios~\cite{TharushikaPervasiveARPublic24}.

It is unclear how this translates to challenges, inefficiencies, or engagement changes in collaboration. For example, AR users could suffer from the tunneling effect~\cite{SuttonLookOverThere22} where they focus only on the AR instructions and do not pay attention to the surroundings. Partners could become disengaged with the task, waiting for their partner to make all decisions, or feel a lack of involvement. \textcolor{black}{Asymmetric scenarios may also affect communication and interaction between participants with unequal access to information, influencing how users perceive and experience shared AR environments~\cite{RegenbrechtToSeeBeSeenEthics24}.} To gain an understanding of the effects of asymmetrical AR on collaboration, we defined three research questions that guided our research:

\begin{description}
    \item[RQ1:] Can improvement in objective performance (success, completion time) in symmetrical AR scenarios be observed in asymmetrical AR?
    \item[RQ2:] How does asymmetric AR affect interpersonal interaction (communication, perceived leadership) and subjective measurements (workload, difficulty, satisfaction, confidence)?
    \item [RQ3:] How does asymmetric AR affect gaze behavior during collaboration?
\end{description}

To answer these questions, we conducted a user study (n = 24, 12 pairs) in which participants solved a tangram puzzle in pairs. Participant wore either a HoloLens 2 that provided AR support or Project Aria Gen 1 glasses (Aria) that only tracked their pose and eye gaze~\cite{engel2023projectaria}. They solved the puzzles either in a symmetrical (both participants either using no AR or having AR) or asymmetrical (only one participant has access to AR) configuration (Figure~\ref{fig:teaser}). 


We found that having access to AR always improved the completion time but did not lead to a reduction in errors. We also found that asymmetric AR had a strong influence on team dynamics. While participants contributed similarly towards solving the task in the symmetric constellations, the person with AR access became the de facto leader who proactively solved the task and led the discussion in the asymmetric constellations.
Subjectively, participants reported that unequal access made collaboration more challenging, affecting communication, perceived leadership, and overall satisfaction. These findings highlight both the benefits of AR for collaborative tasks and the potential drawbacks of asymmetric access, emphasizing the importance of considering how guidance is distributed among team members.

The main contributions of our paper are as follows:

\begin{itemize}
\item We present the first study that investigates the effects of asymmetrical access to AR on collaboration.
\item We provide an in-depth analysis of the user participation in the task, user focus, user interaction and communication with their partner, as well as performance.
\item We show that AR always improves the performance on objective measures; however, this is less so for communication, engagement, or subjective preference.
\end{itemize}

\section{Related work}

Collaboration, both remote and co-located, is a key application of mixed reality systems. We provide an exploration of prior work on collaborative mixed reality environments and eye gaze behavior and analysis in collaborative contexts.

\subsection{Collaboration in Mixed Reality}

Augmented reality possesses the ability to transform how users work and collaborate in a space. It allows users to visualize complex three-dimensional data embedded directly in their real space using a head-mounted display (HMD) \cite{studierstube} or handheld devices \cite{SchallHandheldAR2009}. It enables collaborating remotely from anywhere in the world \cite{remote2, OdaVirtualReplicas, remote1}. As well as in co-located contexts enhancing collaboration and allowing users to share complex visualizations, such as "X-Ray" vision while performing a biopsy \cite{bajura}, or large-scale urban design \cite{ParaschivoiuCityCraft25}. Supporting this potential, Billinghurst et al. found that collaborative performance in AR was comparable to face-to-face interaction, while both differed significantly from collaboration using a shared projection screen \cite{Billinghurst02CollaborativeAugmentedReality}. These AR interfaces allow the space to be seamlessly combined with the communication space, making them a superior form of collaboration over other computer-supported methods \cite{billinghurst1999collaborative}. Such interfaces can support natural interaction and collaboration in real-world tasks \cite{Ohshima1998ARsup2A}. \textcolor{black}{Prior work has also shown that in-situ AR HMD overlays can improve individual \cite{Ariansyah22MaintenanceAssembly, Tang03ARAssembly}, and collaborative \cite{FangCo2iAR} task performance and reduce cognitive load in maintenance and inspection tasks.}

While co-located collaboration has been widely explored, it has mainly focused on symmetric scenarios, where all participants have access to the AR content \cite{Sereno2022CollaborativeWorkARSurvey, ENS201981}. \textcolor{black}{Asymmetry can arise in terms of technology as well as roles. hereby, roles defines the tasks a partner is in charge of, while technology refers to the devices partners have access to.} Asymmetric scenarios have mainly consisted of remote collaboration scenarios that combine virtual reality (VR) and AR \cite{Grandi19AsymmetricCollab, LeePanorama17, asymm1, YinCoPresence25} or desktop and AR \cite{BillinghurstWearCom01}. In the case of co-located scenarios, research focuses on how to share content \cite{FranzShareARMuseum19, JansenShARe}, spaces \cite{KhanShadowsOfReality25}, or ownership and social norms \cite{PoretskiAsymNorms18}. Asymmetric co-located collaboration has not been extensively studied. Wells et al. found that device configuration (tablet vs. phone) influences collaboration patterns, with single-device setups leading to more independent work and lower communication compared to asymmetric multi-device configurations \cite{WellsCoLocatedMobileAR22}. \textcolor{black}{Schr\"{o}der et al.~\cite{Schroder2023CHI} studied collaboration when participant could freely switch between a desktop, AR, and VR workstation, each with its own role and capability. While they found that participants mostly worked in asymmetric constellations, this is likely due to the asymmetric roles and is not an indicator that technology asymmetry is preferable in collaboration scenarios with symmetric roles.}

In pervasive AR environments, users may encounter different AR content even when occupying the same physical space and not performing a collaborative task. These asymmetric experiences can introduce ethical concerns, reduce trust, and create divisions in how users perceive and interact with one another \cite{RegenbrechtToSeeBeSeenEthics24}. In contrast to collaborative settings, unequal access to AR information in pervasive environments can also lead to information envy, feelings of isolation, and distrust between individuals \cite{TharushikaPervasiveARPublic24}.

Some studies have reported that in co-located AR settings, as visualizations become more complex, interaction within the collaborative group decreases, and communication becomes less dynamic \cite{WellsCollabAR2020}. In the case of handheld AR in co-located collaboration, users focus more on their device as opposed to the other collaborator \cite{PoretskiCoordination21}. With AR content attracting visual attention, both the AR elements and background scene jointly affect where users focus \cite{DuanSaliency22}. This can be used to guide users' focus, directing attention and keeping them focused on the AR content for longer \cite{SuttonLookOverThere22}. However, balancing this in co-located collaboration settings can be challenging, as strong attention to AR content may reduce direct visual engagement with collaborators \cite{YangFosteringArIllusion24}.

\subsection{Eye gaze in AR}

Eye gaze is an important component of visual communication cues in co-located collaboration \cite{KrautVisualInfo03}. Gaze provides information about a collaborator’s focus, attention, and intentions, allowing partners to coordinate actions and establish shared understanding during a task \cite{ClarkCommunicationGrounding1991}. Mutual gaze serves as a fundamental nonverbal cue in social interaction, allowing collaborators to coordinate joint attention and establish shared understanding \cite{ArgyleGaze76}. Observing another person’s gaze can guide visual attention and influence where observers direct their own gaze \cite{KuhnYouLookWhereILook09}. Gaze cues also help collaborators coordinate and anticipate each other's actions during shared activities \cite{HuangGazePatterns15}.

In AR scenarios, eye tracking has become a critical tool for understanding users' attention and provides a wealth of different interaction techniques ~\cite{Plopski22}. Where gaze sharing via gaze visualization has been shown to be an effective way of enhancing collaboration \cite{JingEyeSee21, LeeRemoteSharedGaze17}. However, poorly designed gaze-sharing systems may also inadvertently draw attention away from their partner or task information \cite{ZhangLookTogether17}. Gaze data may also be used to categorize user behavior and activities and adapt virtual content to the task \cite{Bektas23}.

Eye-tracking data can also be utilized to analyze gaze behavior in a post-processing step to understand cognitive processes when confronted with different types of stimuli. In the context of AR, the stimuli consist of physical and virtual objects. Especially when designing AR environments with situated visualizations, the analysis of spatial understanding becomes important~\cite{Kurzhals22}. Various works provide a framework that visualizes heatmaps, scarf plots, or movement trajectories utilizing users' gaze behavior within the reconstructed 3D environment~\cite{Oishi21, Oeney22}.

\section{System overview}

\begin{figure}[t]
    \centering
    \includegraphics[width=1.0\linewidth]{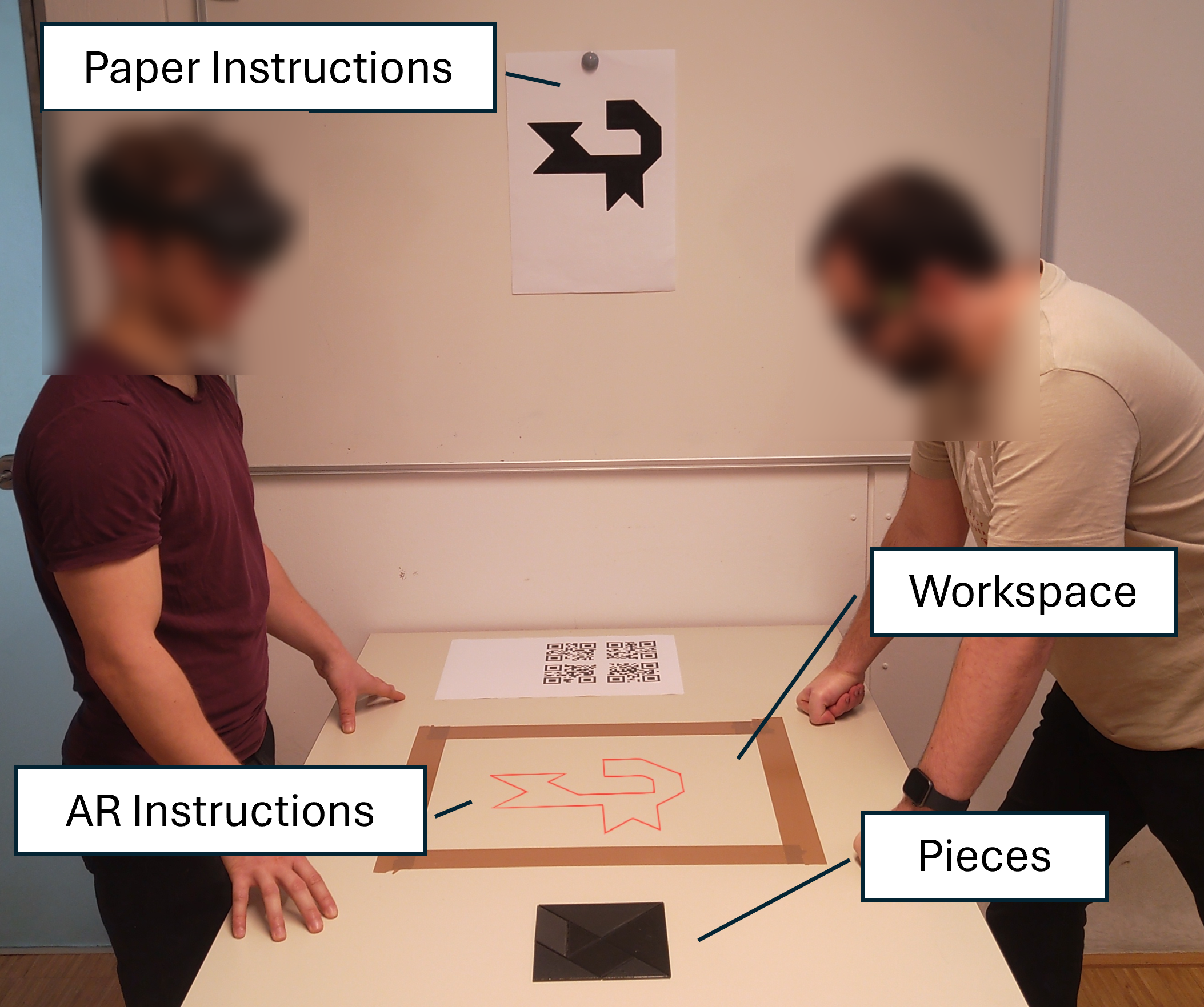}
    \caption{The AR instructions are displayed within the designated workspace, while the paper instructions are positioned on the wall. The tangram pieces are arranged in their starting configuration prior to the start of the task.}
    \label{fig:experiment_layout}
\end{figure}

For our experiment, we chose a tangram puzzle task, as it can \textcolor{black}{reveal} the participants' focus, does not require prior knowledge, and can present variations of similar complexity. It has also been utilized in prior studies that explore collaboration in AR~\cite{JingEyeSee21, LeeRemoteSharedGaze17, JihyeTangram}. Tangram puzzles consist of seven pieces: five triangles (two large, one medium, and two small), one square, and one parallelogram. These pieces must be assembled to form a target shape using all pieces, with no overlaps and with each piece touching at least one other piece. The shape is shown on an \textcolor{black}{A3 printout attached to the wall and must be assembled in a designated workspace centrally located} between the participants (Figure~\ref{fig:experiment_layout}). \textcolor{black}{To avoid oversimplifying the task for AR users, we only show an outline of the final shape in the workspace. The provided outline is a translated view of the wall instructions and is centered and neutrally oriented in the designated workspace.} This provides an advantage in that no mental alignment between the \textcolor{black}{paper} instructions and the assembly area must be made, but does not provide a solution to the problem.

Prior studies exploring gaze behavior in collaboration used the same headset across all conditions, regardless of the presence of AR overlays~\cite{Pathmanathan24}. As displays that block the user's perspective can negatively affect interaction, e.g., due to a lack of eye contact~\cite{nilsson2009using, PrytzEyeContact10}, we chose to use an optical see-through HMD (HoloLens 2) only when AR instructions were presented. \textcolor{black}{This reflects real-world scenarios where only one device is available.} When no AR content was presented, participants wore Aria glasses~\cite{engel2023projectaria} that tracked their gaze and movement in the environment but did not include a display. It thus provides a natural view of the partner's eyes, similar to wearing regular glasses. 


To align the tracking information between the HoloLens 2 and the Aria, we placed a QR code marker $Q$ onto the table.
Before each session, participants wearing the HoloLens 2 were asked to look at the QR code to estimate the transformation $^{H}_{Q}\mathrm{T}_{i}$ from the device's current world frame $H_{i}$ to $Q$. On the HoloLens 2 we displayed a red outline around the marker once it was detected and asked participants to visually confirm that it was placed correctly. To avoid drift of virtual content, an anchor was placed at the location of the detected marker, and all information was rendered relative to it, resulting in a stable augmentation for all participants. 

The gaze of the user wearing the HoloLens 2 was recorded using ARETT \cite{kapp2021Arett} in the device's coordinate space $H_{i}$ while the device position was recorded in $Q$. We aligned the gaze information by computing the transformation $^{H}_{Q}\mathrm{T}_{i}'$ by using an absolute transformation via Umeyama’s method~\cite{UmeyamaAbsoluteTransform} between the gaze origin and the device position for each recording.

For the participant wearing the Aria glasses, in addition to the eye gaze data, the device captured egocentric video, hand tracking, SLAM maps of the environment, and audio. To process the recordings, we first anonymized them using EgoBlur~\cite{raina2023egoblur} and removed all audio. The recordings were then analyzed with the multi-device Machine Perception Services (MPS) to place all device tracking information into the same coordinate frame as well as to compute the user's eye gaze. We then detected and estimated the pose of the QR code in a dedicated recording to establish the transformation $_{Q}^{A}\mathrm{T}$. 

To control the AR content shown on the HoloLens 2, we use a server application. The server application starts eye gaze recording, toggles puzzle instructions, and toggles QR code outlines. Both applications were developed in Unity 2020.3.24f1 and utilized Riptide Networking\footnote{\url{https://github.com/RiptideNetworking/Riptide}} for network communication. The HoloLens 2 and Aria recorded the device poses at 30 fps. HoloLens 2 recorded the eye gaze at 30 fps and Aria at 60 fps.


\section{User study}

Our goal was to study how participants behave when collaborating in asymmetric conditions in augmented reality. \textcolor{black}{To this end, we employed a dyadic study design (N = 24, 12 pairs), consistent with prior research \cite{JihyeTangram, JingEyeSee21, YangFosteringArIllusion24}. Following the taxonomy defined by Sereno et al.~\cite{Sereno2022CollaborativeWorkARSurvey}, our study featured symmetric roles and asymmetric technology.}  

\subsection{Task}


\begin{figure}[tb]
    \centering
    \includegraphics[width=1.0\columnwidth]{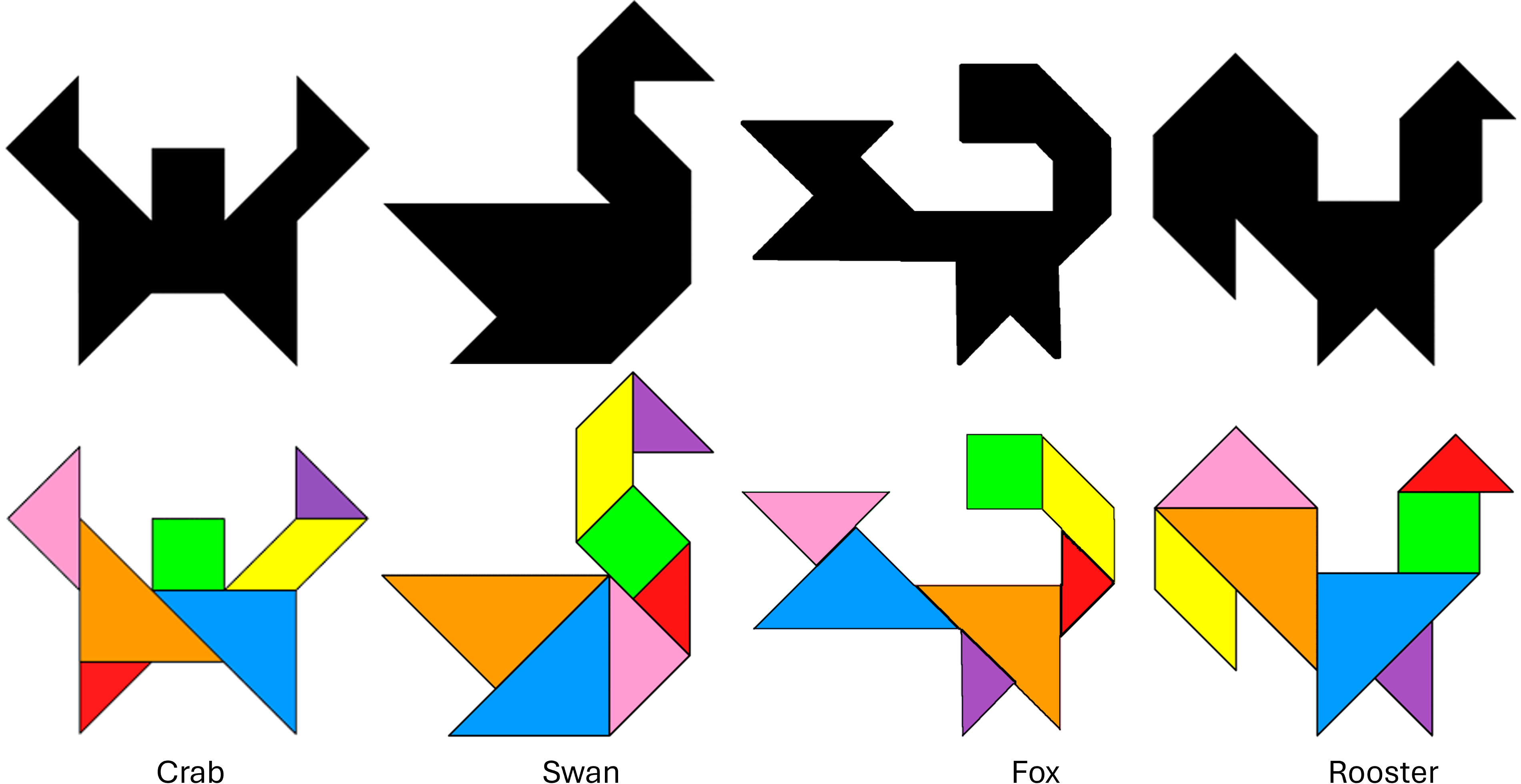}
    \caption{The provided paper instructions (top) along with the puzzle solution (bottom).}
    \label{fig:instructions}
\end{figure}







Participants solved four distinct puzzles (crab, swan, fox, and rooster shown in Figure~\ref{fig:instructions}) so that no puzzle was seen more than once. Participants were given five minutes to complete each puzzle within an assembly area. \textcolor{black}{This duration was chosen to present a challenge but not be impossible to achieve. This duration has also been used in prior studies that utilized tangram puzzles~\cite{JingEyeSee21}.} While solving the task, participants were asked not to bring the puzzle pieces close to the instructions on the wall.

\textcolor{black}{To ensure the puzzles were of similar difficulty, we recruited ten participants who solved six randomly selected puzzles from the animal category of an online database\footnote{\url{https://www.tangram-channel.com/}} within a time limit of 5 minutes each. Each puzzle required a single set of tangram pieces.} We chose the four most difficult with an average completion time of more than 4 minutes. An additional puzzle was selected for task demonstration. These participants did not take part in the main study.




\subsection{Conditions}
\begin{figure}[t]
    \centering
    \includegraphics[width=1.0\linewidth]{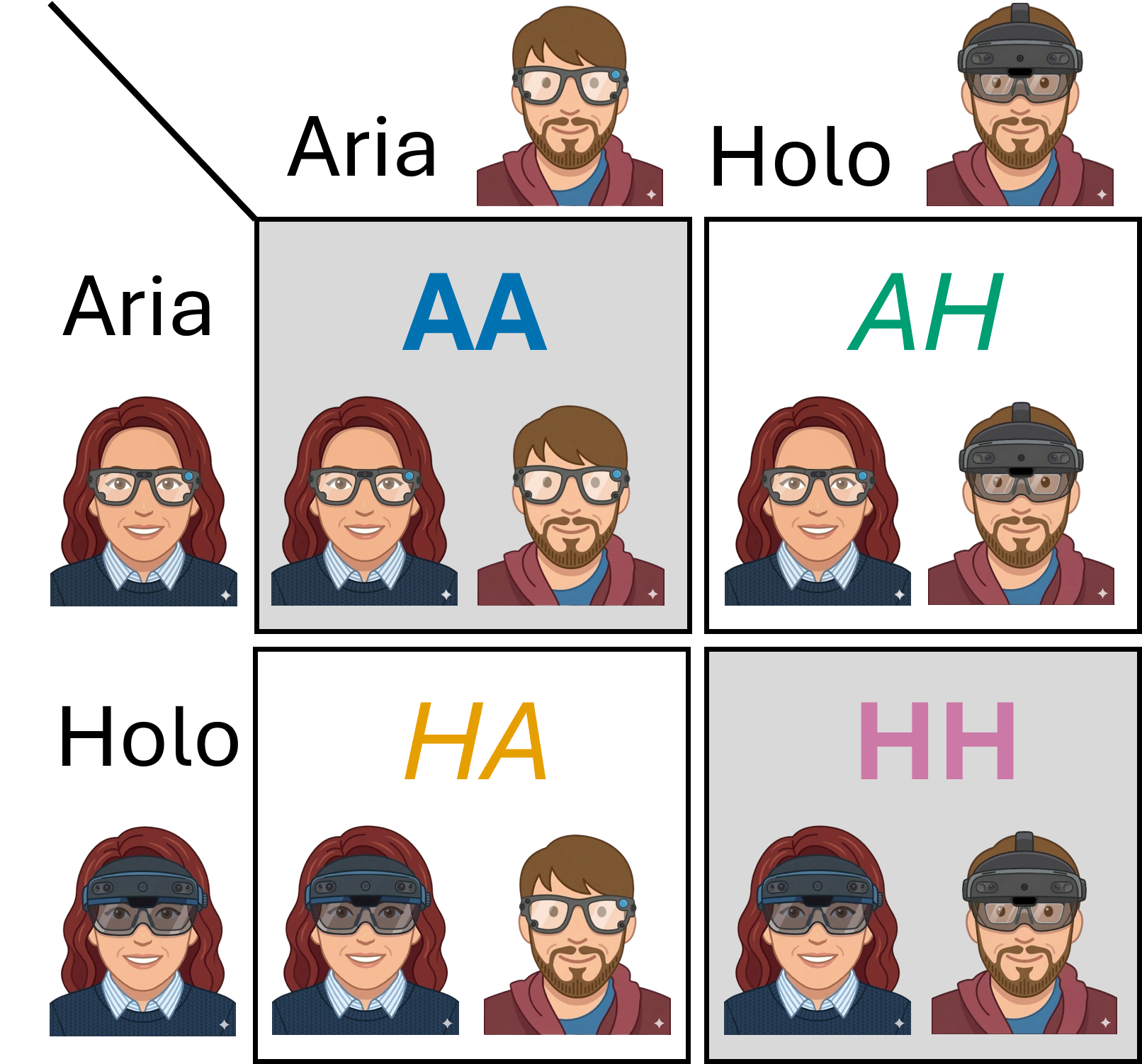}
    \caption{Illustration of participant configurations. Symmetric conditions (\conAA{}, \conHH{}) are shown in bold with a gray background, while asymmetric conditions (\conHA{}, \conAH{}) are italicized on a white background.}
    \label{fig:conditions}
\end{figure}

Our study was designed as a within-subjects experiment. Participants solved the task under four conditions: two symmetric conditions (\conAA{}, \conHH{}), in which AR instruction access was equal, and two asymmetric conditions (\conAH{}, \conHA{}), in which only one participant had AR access (Figure~\ref{fig:conditions}). The characters that make up each condition indicate the device worn by the participant and reflect AR access from that participant’s perspective. For example, in an \conAH{} condition, the first character “A” refers to the participant’s device, the Aria glasses, meaning they did not have access to AR instructions. The second character, "H," refers to the partner’s device, the HoloLens 2, indicating that the partner did have AR access. Meaning that all \conAH{} scenarios are from the perspective of a participant without AR access while their partner has AR access, and all \conHA{} scenarios are from the perspective of a participant with AR access while their partner does not. 

\subsection{Procedure}

Participants were welcomed by the experiment supervisor and received an explanation of the experiment task. The participants then filled out an informed consent form and were assigned a participant ID and location. After the calibration of the HoloLens 2 eye gaze tracking, there followed a detailed description of the task accompanied by a brief demonstration of the AR instructions. \textcolor{black}{Participants were assigned a position on each side of a table and were asked to remain in the assigned location for the duration of the experiment.}


When participants had no more questions, the experiment commenced with the first puzzle. Participants were given the device assigned for the puzzle, either the HoloLens 2 or the Aria glasses. In the case of the Aria glasses, they would perform an eye gaze calibration, as it is not saved between recordings. For the HoloLens, participants were asked to look at the QR codes on the table and to confirm that they could see a red outline that indicated successful localization. 

Participants were then asked to stand at the assigned location and to turn away from the table between them. Once the experiment supervisor started the recordings and hung up the paper instructions on the wall, a tone indicating the start of the experiment was played, participants turned around, and they began solving the puzzle. After five minutes or when the participants agreed they were finished, a tone played indicating the end of the experiment.

After each puzzle, participants completed the NASA Task Load Index (NASA-TLX)~\cite{nasa-tlx} and provided subjective feedback. Once all four puzzles were completed, participants completed an additional survey collecting their preferences, comparative evaluations, and demographic information. The order of the puzzles and the device assignments was counterbalanced using a balanced latin square design.

The experiment took around one hour to complete, and as a token of gratitude, participants received a bar of chocolate. Additionally, participants not employed by the university received a 10 EUR voucher. This experiment was approved by the \textcolor{black}{Graz University of Technology} ethics committee.

\subsection{Participants}

We recruited 24 participants, 12 dyads (3 female, 21 male; mean age 27.63 years, SD 4.07, range 20-37), from the student and staff population at our university through email and word-of-mouth elicitation. To avoid participants being reluctant to share their thoughts, we asked participants to register with someone they are somewhat familiar with (co-workers, study peers, etc.). We explicitly asked participants not to take part with a significant other or family member to avoid pre-established roles. Participants rated themselves with an average familiarity of 5.67 (SD 1.13) on a seven-point Likert scale, with 7 indicating 'Extremely familiar.' This result suggests that the sample reflected the intended level of interpersonal familiarity. On average, participants rated their familiarity with Extended Reality (XR) a 3.13 (SD 1.96) on a 1-7 scale, with 7 indicating 'Extremely familiar.'

\subsection{Measures}

To answer our research questions, we collected both objective and subjective measures. 

\subsubsection*{RQ1}

\paragraph*{Task completion time} denoted the time taken to solve the puzzle or 300 seconds (time limit reached), whichever was lowest. We've accepted incorrect solution times, as both participants needed to agree that the puzzle was solved to end the time, and while in the case of an incorrect solution there were errors in the final result, the participants believed it to be solved correctly. 

\paragraph*{Success rate} counted the number of correctly solved puzzles within the time limit.

\subsubsection*{RQ2}

\paragraph*{NASA-TLX} rated the participants' workload on a scale of 1-21. For analysis we used the raw NASA-TLX score scaled to 0-100.

\paragraph*{A custom questionnaire} we designed to gain further insights into the participants' engagement with the task and the partner in different conditions. For our questionnaire we used a 7-point Likert scale (1 = Strongly disagree, 4 = Neutral, 7 = Strongly agree). 

\paragraph*{Free-form feedback} was collected after each condition and at the end of the experiment to elicit insights into the participants' considerations.

\paragraph*{Video recording} of the experiment was analyzed to determine how many actions participants made towards solving the task. We counted deliberate placements or replacements of pieces with the apparent goal of advancing toward a solution. We excluded fine-grained manipulations such as small rotations, nudging, or alignment adjustments. \textcolor{black}{A single researcher codified all videos for consistency.}

\paragraph*{Audio recording} of the experiment was analyzed to determine how participants communicated while solving the task and how much they spoke to communicate with their partner. We transcribed communications utilizing Whisper~\cite{whisper} run offline on a desktop machine. \textcolor{black}{A single researcher then manually diarized the conversations, maintaining all transcribed communication.} We analyzed the number of words per minute (WPM) and the percentage of words spoken by the participants.

\subsubsection*{RQ3}
\paragraph*{Eye Gaze} denoted the percentage of time participants spent fixating on predefined areas of interest (AOI), including the workspace, the wall-mounted instructions (Wall), the original location of the puzzle pieces (Pieces), and the other participants head. To detect fixations onto an AOI, we required the gaze to remain within the AOI for at least 200 ms, a typical fixation duration during search and scene viewing~\cite{andrews1999idiosyncratic}.

\section{Results}

A Shapiro-Wilk test indicated that our data did not satisfy the normality assumption in most cases; therefore, nonparametric tests were used for all evaluations. Data was analyzed using a Friedman test followed by pairwise Wilcoxon signed-rank post hoc tests with Bonferroni correction. Statistical significance was determined using a threshold of $\alpha \leq 0.05$. All analyses were performed in R using the \texttt{rstatix} (v0.7.2) and \texttt{PMCMRplus} (v1.9.12) packages.


\subsection{Performance}

We analyzed task success (solved vs. not solved or incorrect) using Cochran’s Q test. Cochran’s Q test was chosen because the outcome is dichotomous (success, failure) rather than ordinal. Participants in the \conAA{} condition successfully solved the puzzle in 5 of 12 trials (42\%); \conAH{} in 9 of 12 trials (75\%); \conHA{} in 10 of 12 trials (83\%); \conHH{} in 8 of 12 trials (67\%). We did not find statistically significant differences between the conditions (Q(3) = 4.42, p = 0.22). 

\begin{figure}[t]
    \centering
    \includegraphics[width=1.0\linewidth]{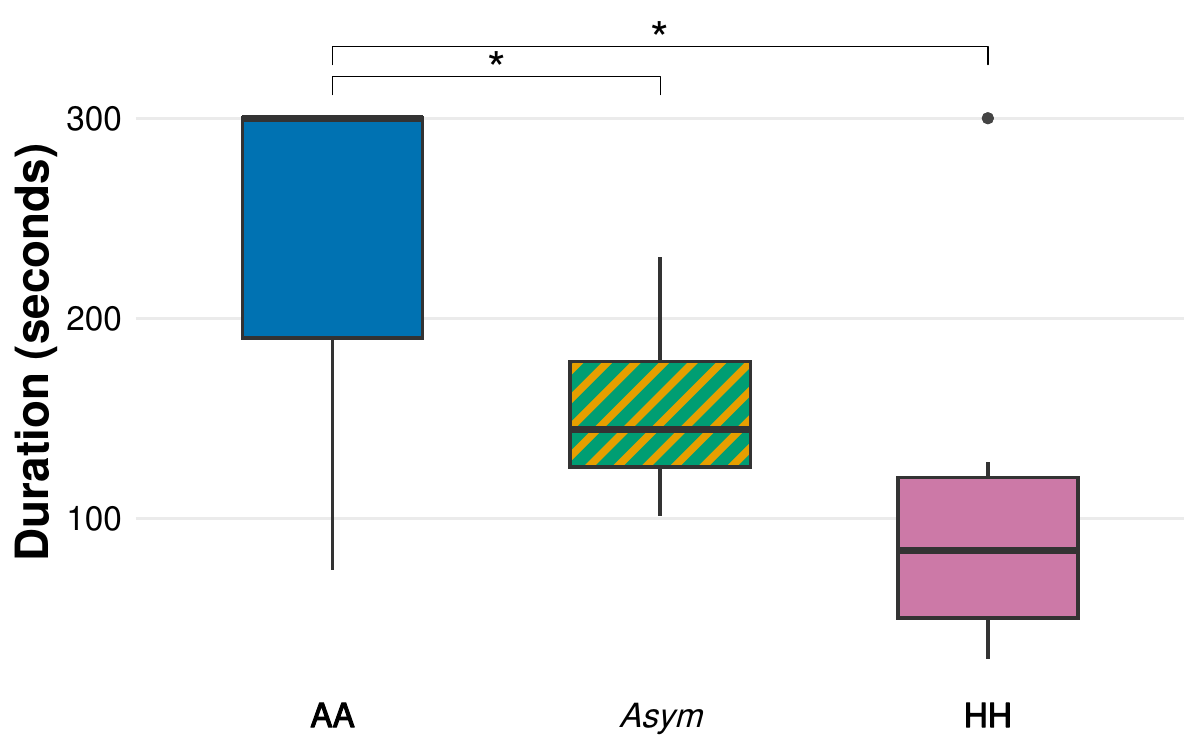}
    \caption{Task completion time results. The \conAH{} and \conHA{} conditions were combined into a single \textit{Asym} condition, as they represent the same condition with reversed participant roles ($*: p_{\mathrm{adj}}<0.05$).}
    \label{fig:performance}
\end{figure}

To analyze task completion times,  we combined the two asymmetric conditions (\conAH{} and \conHA{}) into a single "\textit{Asym}" condition. This is to account for the same outcome being recorded for \conAH{} for one participant and \conHA{} for their partner.
On average, participants completed the task in the \conAA{} condition in $\bar{X} = 241.08s$, $SD = 89.66$; Asym: $\bar{X} = 153.25s$, $SD = 43.41$; \conHH{}: $\bar{X} = 113.00s$, $SD = 92.57$ (Figure~\ref{fig:performance}). We found significant differences in completion times between the conditions($\chi^2(2)= 12.3$, $p < 0.01$, $W = 0.51$, large effect). Participants were significantly slower in the \conAA{} condition than \textit{Asym} ($p_{\mathrm{adj}} = 0.04$) and \conHH{} ($p_{\mathrm{adj}} = 0.01$). No difference was detected between \textit{Asym} and \conHH{} ($p_{\mathrm{adj}} = 0.33$).


\subsection{Interaction}

\begin{figure*}[t]
    \centering
    \subfloat[Pieces Placed]{
    \includegraphics[width=.45\linewidth]{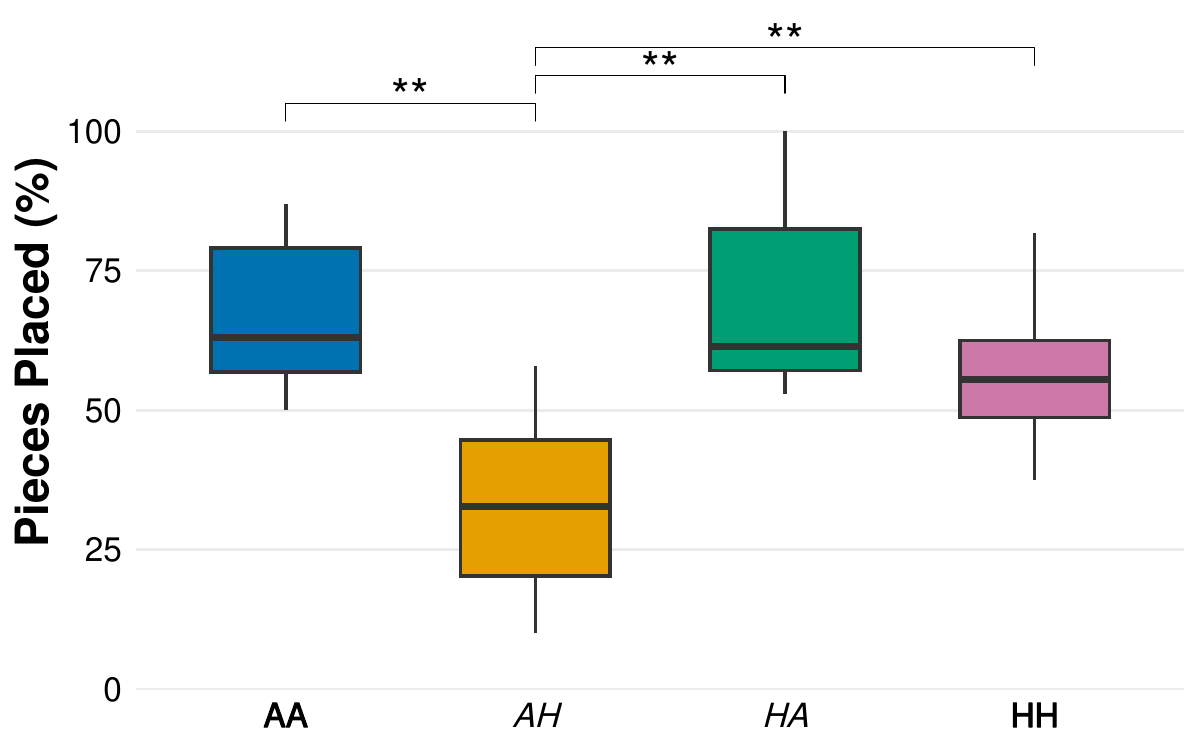}
    \label{fig:interaction}
    }
    \subfloat[Words Spoken]{
    \includegraphics[width=.45\linewidth]{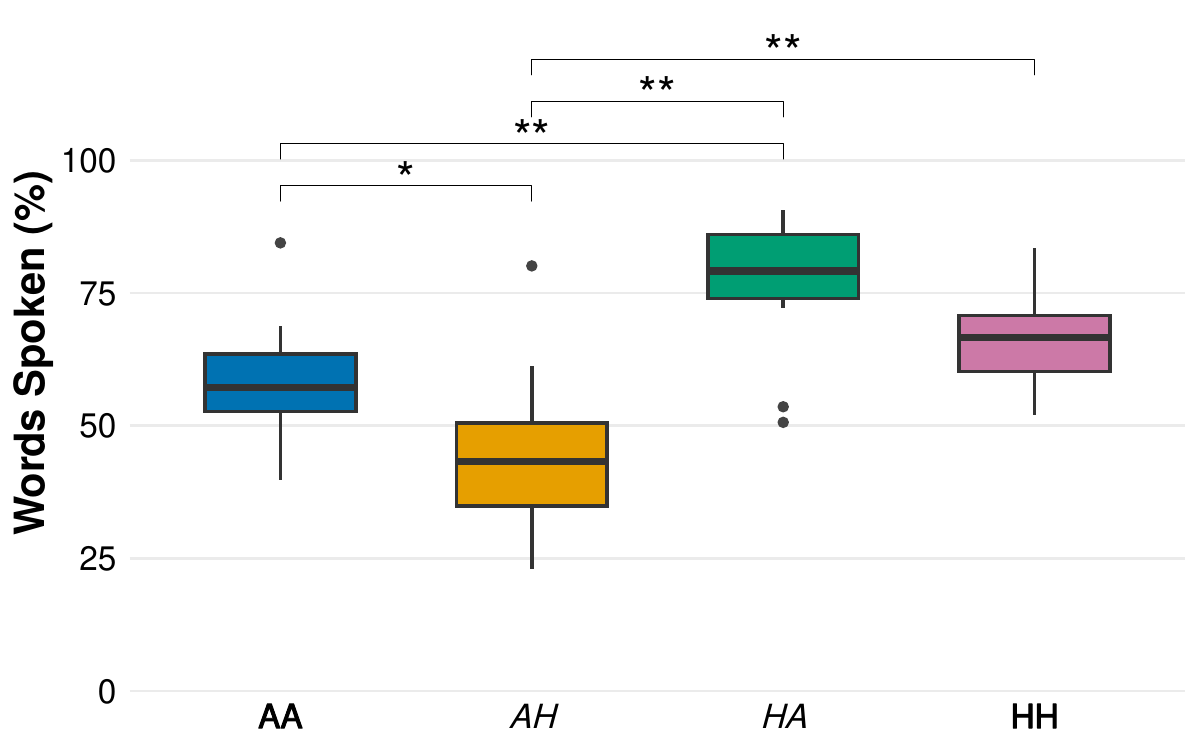}
    \label{fig:communication}
    }
    \caption{Engagement with the task during asymmetric conditions (\conAH{} and \conHA{}) by participants who were more active during the symmetric conditions (\conAA{} and \conHH{}) was affected by access to AR instructions. When they had had access to the AR instructions (\conHA{}), they placed a higher percentage of pieces and spoke more. However, when their partner had access to the AR instructions and they did not (\conAH{}), they took a less active role in the task, placing significantly fewer pieces and speaking significantly less. ($**: p_{\mathrm{adj}}<0.01$; $*: p_{\mathrm{adj}}<0.05$)}
    
\end{figure*}

To examine how participants contributed to puzzle solving, we analyzed the percentage of pieces they placed with intent by watching the video of the puzzle assembly. From each group we selected the participant who was more proactive in the symmetric conditions \conHH{} and \conAA{} to account for proactive and passive group dynamics. On average, the active participant placed $\bar{X} = 66.70\%$, $SD = 13.67\%$ of the pieces in \conAA{}; $\bar{X} = 33.37\%$, $SD = 16.05\%$ in \conAH{}; $\bar{X} = 71.32\%$, $SD = 17.72\%$ in \conHA{}; $\bar{X} = 55.72\%$, $SD = 12.28\%$ in \conHH{} condition (Figure~\ref{fig:interaction}).
We found significant differences ($\chi^2(3) = 23.7$, $p < 0.01$, $W = 0.66$, large effect) between the conditions. Participants placed significantly fewer pieces in the \conAH{} condition than in all the other conditions ($p_{\mathrm{adj}} < 0.01$). No other differences were detected.



\subsection{Communication}


While solving the task, participants spoke on average at a similar pace: \conAA{} condition $\bar{X} = 91.56$ WPM, $SD = 19.35$; \conAH{}: $\bar{X} = 99.38$ WPM, $SD = 29.53$; \conHA{}: $\bar{X} = 102.57$ WPM, $SD = 22.80$; \conHH{}: $\bar{X} = 101.73$ WPM, $SD = 29.11$. We found no significant differences between the conditions ($\chi^2(3) = 3.30$, $p = 0.35$, $W = 0.09$, small effect).

To analyze if the communications were one-sided, we selected the participant who was more proactive (spoke more) in the symmetric conditions (\conAA{} and \conHH{}). On average, the more active participant spoke (as a percentage of total words spoken) in the \conAA{} condition: $\bar{X} = 59.01\%$, $SD = 11.29\%$; in the \conAH{} condition: $\bar{X} = 44.41\%$, $SD = 15.90\%$; \conHA{}: $\bar{X} = 77.01\%$, $SD = 13.06\%$; \conHH{}: $\bar{X} = 67.02\%$, $SD = 9.52\%$ (Figure~\ref{fig:communication}). We found significant differences between the conditions ($\chi^2(3) = 27.4$, $p < 0.01$, $W = 0.76$, large effect). Post-hoc tests showed that participants spoke significantly less in \conAH{} compared to \conAA{} ($p_{\mathrm{adj}} = 0.02$), \conHA{}, and \conHH{} ($p_{\mathrm{adj}} < 0.01$). They also spoke significantly more in \conHA{} than \conAA{} ($p_{\mathrm{adj}} < 0.01$).




\subsection{Eye Gaze}

\begin{figure*}[t]
    \centering
    \includegraphics[width=1.0\linewidth]{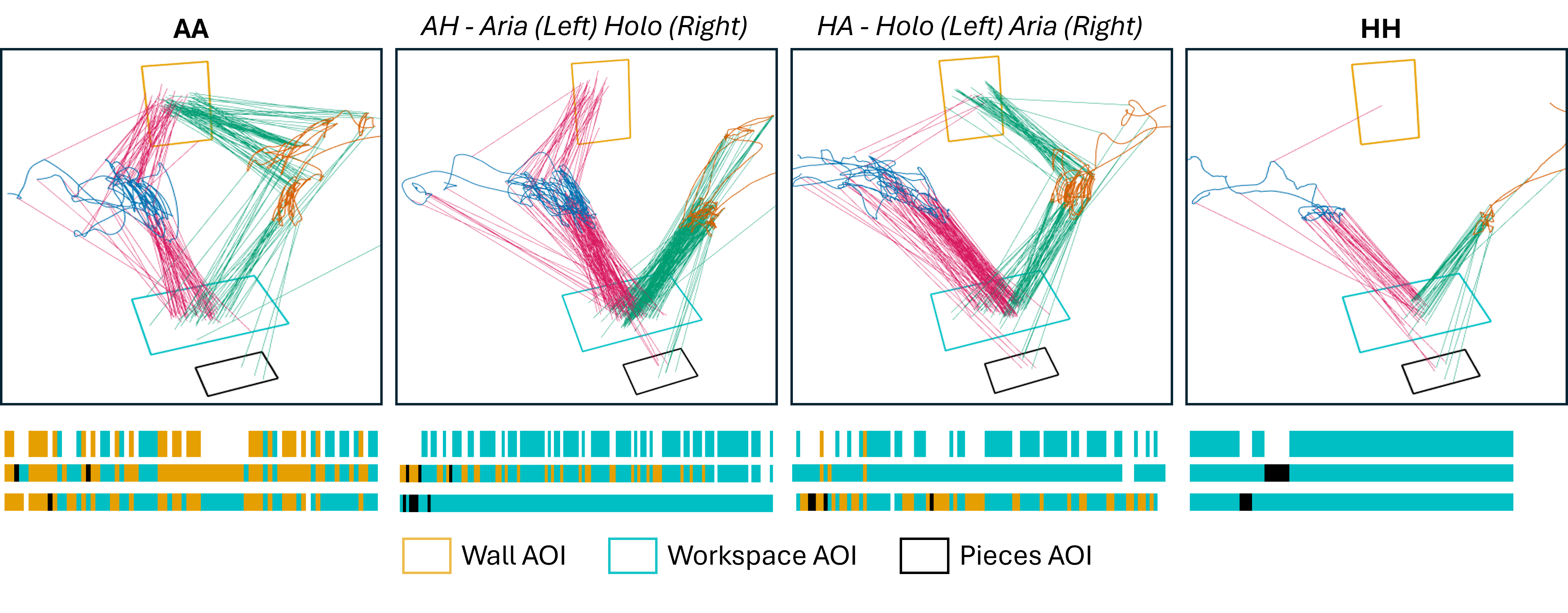}
    
    \caption{Gaze trajectories and timelines for one group across all conditions. Trajectories are visualized at 1 fps, with gaze not inside an AOI removed for clarity. Timelines are shown at a one-second resolution, with the dominant fixation within each second displayed. Mutual gaze is shown in the top row, the left participant in the middle row, and the right participant in the bottom row. In the \conAA{} condition (left), gaze is relatively balanced between the wall and workspace AOIs. In the asymmetric conditions \conAH{} (middle-left) and \conHA{} (middle-right), participants with AR access primarily focus on the workspace, while those without AR exhibit a more evenly distributed gaze between AOIs. In contrast, the symmetric \conHH{} condition (right) shows gaze concentrated almost entirely on the workspace.}
    \label{fig:trajectory}
\end{figure*}

We removed eye gaze data from 9 of 96 individual trials due to device failures (4 HoloLens 2, 5 Aria). For eye gaze analysis, we employed a Skillings-Mack test, which is robust to missing values, with multiple Wilcoxon tests and Bonferroni correction as post hoc evaluations. The gaze distribution and timeline of one group across all conditions can be seen in Figure~\ref{fig:trajectory}.

\begin{figure}[t]
    \centering
    \includegraphics[width=1.0\linewidth]{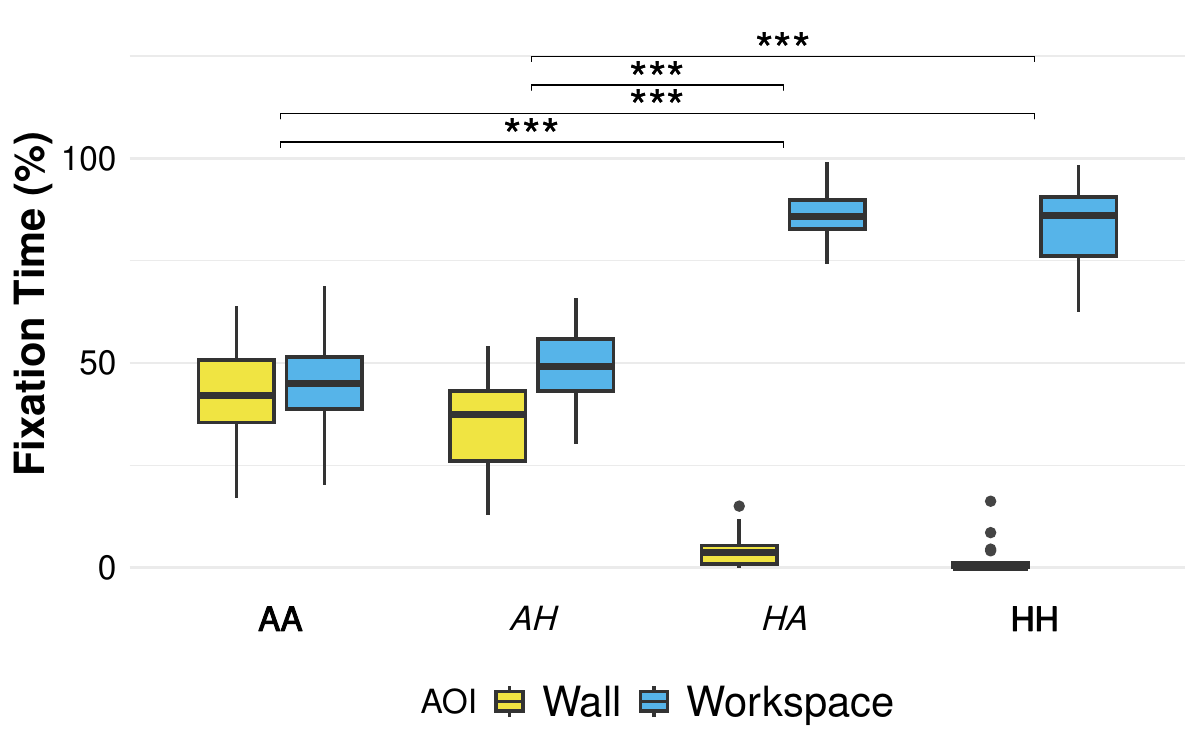}
    \caption{Percentage of time looking at the workspace and paper instructions by condition ($***: p_{\mathrm{adj}}<0.001$).}
    \label{fig:fixationAOI}
\end{figure}

Fixations on the \textbf{Head} AOI were generally very low across all conditions ($<1\%$), with many trials containing no fixations on this AOI. Due to this sparsity and the resulting low number of observations per condition, we do not report detailed statistics for this AOI. This indicates that participants rarely looked directly at their partner during the task. The total fixations (as a percentage of trial duration) for each AOI are reported in Table~\ref{tab:fixation_percent} and in Figure~\ref{fig:fixationAOI}.




For the \textbf{Workspace} AOI, a Skillings-Mack test confirmed a significant effect of condition ($\chi^2(3) = 47.89$, $p < 0.01$, $W = 0.67$, large effect). Pairwise Wilcoxon signed-rank tests (Bonferroni-corrected) indicated that fixation time in \conHH{} and \conHA{} was significantly greater than in \conAA{} and \conAH{} ($p_\mathrm{adj} < 0.01$).

For the \textbf{Wall} AOI, a Skillings-Mack test showed a significant effect ($\chi^2(3) = 50.03$, $p < 0.01$, $W = 0.70$, large effect), and post-hoc comparisons (Bonferroni-corrected) revealed significantly higher Wall fixation in \conAA{} and \conAH{} compared to \conHH{} and \conHA ($p_{\mathrm{adj}} < 0.01$). 


For the \textbf{Pieces} AOI, a Skillings-Mack test indicated a significant difference ($\chi^2(3) = 8.72$, $p = 0.03$, $W = 0.12$, small effect); however, post-hoc analysis revealed no significant differences.


\begin{table}[b]
\centering
\caption{Mean total fixation time (standard deviation) as a percentage of trial across AOIs and conditions.}
\label{tab:fixation_percent}
\resizebox{\linewidth}{!}{\begin{tabular}{lcccc}
\toprule
AOI & \conAA{} (\%) & \conAH{} (\%) & \conHA (\%) & \conHH{} (\%) \\
\midrule
Workspace & 45.0 (12.4) & 49.6 (10.3) & 86.1 (6.77) & 84.3 (9.77) \\
Wall      & 42.7 (11.2) & 34.5 (11.6) & 4.11 (4.14) & 1.75 (3.85) \\
Pieces    & 2.94 (2.96) & 3.72 (2.97) & 3.57 (3.45) & 4.47 (2.76) \\
\bottomrule
\end{tabular}}
\end{table}

\subsection{Questionnaires}

We analyze the NASA-TLX and our custom questionnaire results to gain insights into how users perceived collaboration, leadership, and communication across the conditions.

\subsubsection{NASA-TLX}

\begin{figure}[t]
  \centering
  \includegraphics[width=1.0\columnwidth]{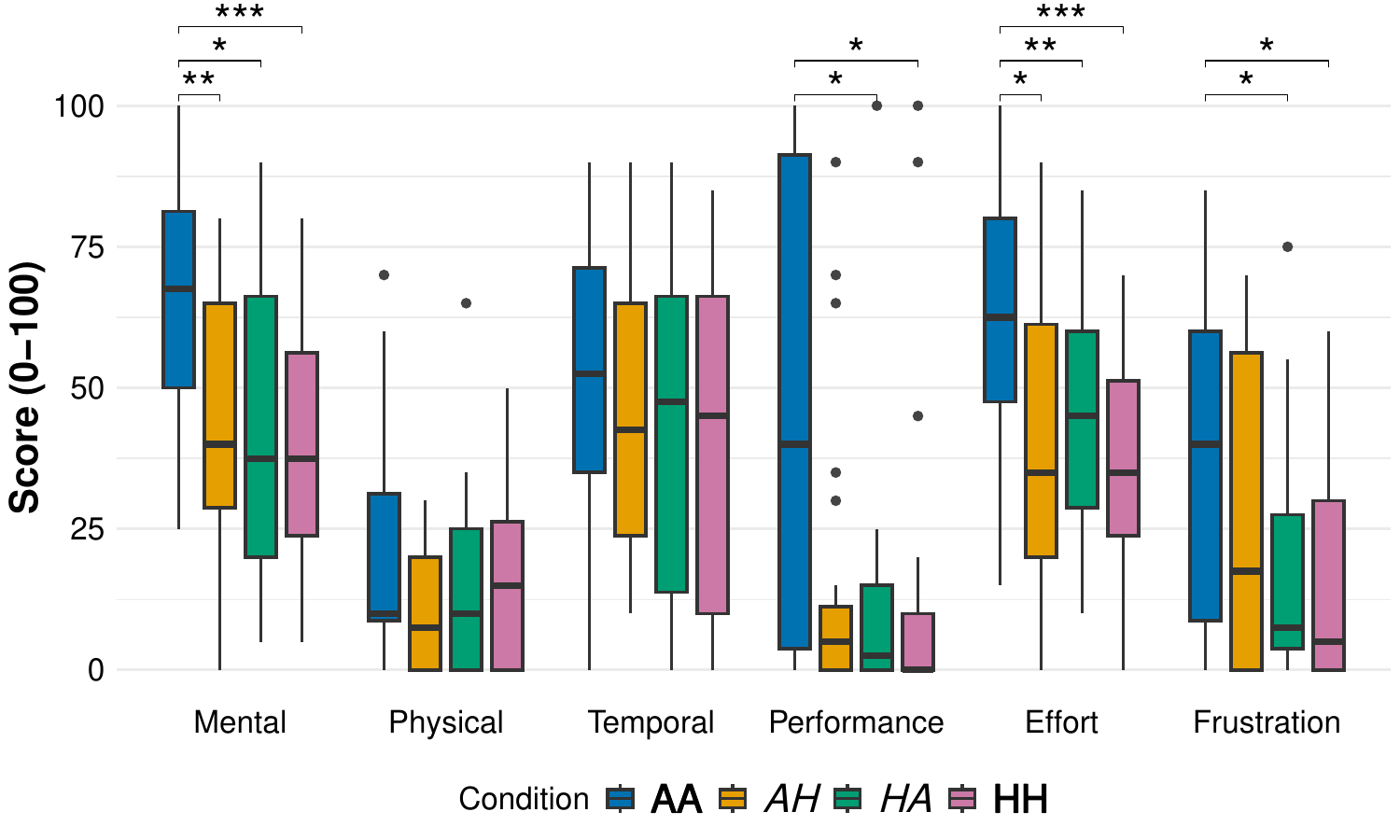}
  \caption{NASA-TLX scores by question and condition (\mbox{$***: p_{\mathrm{adj}}<0.001$}; $**: p_{\mathrm{adj}}<0.01$; $*: p_{\mathrm{adj}}<0.05$).}
  \label{fig:nasa_tlx_boxplot}
\end{figure}

When analyzing the NASA-TLX responses, we utilized the raw values without weighting (Figure~\ref{fig:nasa_tlx_boxplot}). 

Friedman tests across the various conditions revealed significant differences for \textbf{mental demand} ($\chi^2(3) = 17.1$, $p < 0.01$, $W = 0.24$, small effect), \textbf{performance} ($\chi^2(3) = 11.0$, $p = 0.01$, $W = 0.15$, small effect), \textbf{effort} ($\chi^2(3) = 20.4$, $p < 0.01$, $W = 0.28$, small effect), and \textbf{frustration} ($\chi^2(3) = 9.99$, $p = 0.02$, $W = 0.14$, small effect). No significant differences were observed for \textbf{physical demand} ($\chi^2(3) = 3.81$, $p = 0.28$) or \textbf{temporal demand} ($\chi^2(3) = 3.97$, $p = 0.27$).

The pairwise Wilcoxon signed-rank tests revealed significant differences across conditions for several dimensions. For \textbf{mental demand}, scores were significantly higher in \conAA{} compared to \conAH{} ($p_{\mathrm{adj}} < 0.01$), \conHA{} ($p_{\mathrm{adj}} = 0.01$), and \conHH{} ($p_{\mathrm{adj}} < 0.01$). Regarding \textbf{performance}, the \conAA{} condition was rated worse than both \conHA{} ($p_{\mathrm{adj}} = 0.02$) and \conHH{} ($p_{\mathrm{adj}} = 0.02$). For \textbf{effort}, the \conAA{} condition received significantly higher ratings than \conAH{} ($p_{\mathrm{adj}} = 0.01$), \conHA{} ($p_{\mathrm{adj}} = 0.01$), and \conHH{} ($p_{\mathrm{adj}} < 0.01$). In terms of \textbf{frustration}, \conAA{} was significantly higher than \conHA{} ($p_{\mathrm{adj}} = 0.02$) and \conHH{} ($p_{\mathrm{adj}} = 0.02$). No other comparisons reached statistical significance.

  

\subsubsection{Post Condition Survey}

We analyzed participants' responses across 26 survey questions using Friedman tests. The results revealed significant differences across conditions for \textbf{self involvement} ($\chi^2(3) = 34.5$, $p < 0.01$, $W = 0.48$, moderate effect), \textbf{partner involvement} ($\chi^2(3) = 23.2$, $p < 0.01$, $W = 0.32$, moderate effect), \textbf{self engagement} ($\chi^2(3) = 21.1$, $p < 0.01$, $W = 0.29$, small effect), \textbf{partner engagement} ($\chi^2(3) = 18.1$, $p < 0.01$, $W = 0.25$, small effect), \textbf{sense of teamwork} ($\chi^2(3) = 12.7$, $p < 0.01$, $W = 0.18$, small effect), \textbf{confidence} ($\chi^2(3) = 22.7$, $p < 0.01$, $W = 0.32$, moderate effect), and \textbf{self contribution} ($\chi^2(3) = 31.9$, $p < 0.01$, $W = 0.44$, moderate effect).

Regarding the paper instructions, significant differences were observed for \textbf{ease of understanding} ($\chi^2(3) = 20.4$, $p < 0.01$, $W = 0.28$, small effect), \textbf{helpfulness} ($\chi^2(3) = 37.1$, $p < 0.01$, $W = 0.52$, large effect), and \textbf{use} ($\chi^2(3) = 64.7$, $p < 0.01$, $W = 0.90$, large effect) of paper instructions. This was not the case for AR instructions.

No significant differences were found for \textbf{communication effectiveness}, \textbf{alignment with partner}, and \textbf{perceived listening behavior}.

Post-hoc pairwise Wilcoxon signed-rank tests with Bonferroni correction revealed several significant differences across conditions.  

\textbf{Self-involvement}: Participants reported higher self-involvement when they had access to AR instructions. Specifically, self involvement was lower in the case where neither participant had AR access (\conAA{}) compared to when only their partner had AR (\conAH{}) ($p_{\mathrm{adj}} = 0.01$). As well as in (\conAH{}) compared to self-only AR (\conHA{}) ($p_{\mathrm{adj}} < 0.01$) and both participants having AR (\conHH{}) ($p_{\mathrm{adj}} < 0.01$).

\textbf{Partner involvement}: Participants perceived greater involvement from their partners when AR was provided asymmetrically. Partner involvement was higher in the partner only AR condition (\conAH{}) compared to self only (\conHA{}) ($p_{\mathrm{adj}} < 0.01$), and lower in \conHA{} compared to \conHH{} ($p_{\mathrm{adj}} = 0.01$). 

\textbf{Engagement}: For self engagement, participants in \conAH{} reported lower engagement than \conHH{} ($p_{\mathrm{adj}} = 0.02$). Participants viewed their partners engagement as higher when the partner had AR (\conAH{}) compared to \conHA{} ($p_{\mathrm{adj}} = 0.03$) and less in \conHA{} compared to \conHH{} ($p_{\mathrm{adj}} = 0.02$).

\textbf{Sense of teamwork}: Participants reported a lesser sense of teamwork in the asymmetric conditions as compared to when both had access to AR. Specifically, \conHA{} led to lower ratings than \conHH{} ($p_{\mathrm{adj}} < 0.01$), as well as \conAH{} when compared with \conHH{} ($p_{\mathrm{adj}} = 0.03$).  

\textbf{Confidence}: Participants reported higher confidence when they themselves had AR access. Confidence was lower in no AR (\conAA{}) compared to self only AR (\conHA{}) ($p_{\mathrm{adj}} < 0.01$) and both participants having AR (\conHH{}) ($p_{\mathrm{adj}} < 0.01$).  

\textbf{Perceived contribution to the task}: Access to AR instructions increased participants’ perception that they could contribute meaningfully. Ratings were lowest in the no AR (\conAA{}) and partner only AR (\conAH{}) conditions and higher in self only AR (\conHA{}) and both AR (\conHH{}) conditions (\conAA{} vs. \conHA{}, $p_{\mathrm{adj}} = 0.02$; \conAA{} vs. \conHH{}, $p_{\mathrm{adj}} = 0.01$; \conAH{} vs. \conHA{}, $p_{\mathrm{adj}} = 0.01$; \conAH{} vs. \conHH{}, $p_{\mathrm{adj}} < 0.01$).  

\textbf{Use of paper instructions}: Instructional measures were primarily driven by the presence of AR. Participants with AR access reported less reliance on paper instructions (\conAA{} vs. \conHA{}, $p_{\mathrm{adj}} < 0.01$; \conAA{} vs. \conHH{}, $p_{\mathrm{adj}} < 0.01$; \conAH{} vs. \conHA{}, $p_{\mathrm{adj}} < 0.01$; \conAH{} vs. \conHH{}, $p_{\mathrm{adj}} < 0.01$). As well as lower perceived helpfulness of these instructions (\conAA{} vs. \conHA{}, $p_{\mathrm{adj}} = 0.02$; \conAA{} vs. \conHH{}, $p_{\mathrm{adj}} < 0.01$; \conAH{} vs. \conHA{}, $p_{\mathrm{adj}} < 0.01$; \conAH{} vs. \conHH{}, $p_{\mathrm{adj}} < 0.01$).

Finally, additional survey questions also showed significant differences across conditions. Post-hoc analyses indicated that most of these differences were isolated pairwise contrasts (e.g., \conAA{} vs. \conHH{} for overall teamwork, $p_{\mathrm{adj}} < 0.01$) and generally aligned with the broader patterns of involvement, engagement, and confidence described above. These effects highlight further nuances in participants’ perceptions but do not change the overall interpretation of how AR access shaped collaboration and task experience.

We also asked participants after all four conditions to assess for all condition pairs (\conAA{}, \conAH{}, \conHA{}, \conHH{}) whether access to the AR instructions affected communication, leadership, and confidence on a 
7-point Likert scale (1 = Strongly disagree, 4 = Neutral, 7 = Strongly agree). Because each item represents a single comparison, responses were analyzed using one-sample Wilcoxon signed-rank tests against the neutral midpoint (4). Effect sizes are reported using rank-biserial correlation (r).

Participants reported that they felt the way they communicated with the partner changed significantly across all conditions (all $p_{\mathrm{adj}} < 0.01$), They also felt that leadership did not change between the symmetrical conditions (\conAA{}, \conHH{}); however, it changed across all other comparisons (all $p_{\mathrm{adj}} < 0.01$). Finally, access to AR (\conAH{}, \conHA{}, \conHH{}) affected the participants' confidence compared to no AR (\conAA{}) (all $p_{\mathrm{adj}} < 0.01$). We did not find significant differences between the conditions with AR access (\conAH{}, \conHA{}, \conHH{}).

\subsection{Subjective Feedback}

Participants also provided feedback about their overall preferences and which condition they viewed as the fastest, easiest, and most difficult for communication.

\subsubsection{Preference}

In terms of preference, 20 participants preferred the \conHH{} condition, 3 participants preferred the \conAA{} condition, and 1 preferred the \conHA{} condition. With 0 preferring the \conAH{} condition. With one participant remarking regarding the \conHH{} condition:
\\[3pt]

\indent P22: \textit{"[It] felt the most collaborative and easier to align each other['s] ideas and actions."}

\subsubsection{Performance}

When asked if they noticed any difference in their performance for each condition, 8 participants noted differences in the \conHH{} condition, 12 in the \conAA{} condition, 11 in the \conHA{} condition, and 6 in the \conAH{} condition. With 1 participant noticing no difference in any condition. In regards to the asymmetric conditions \conHA{} and \conAH{}, respectively, participants remarked:
\\[3pt]





\indent P4 (\conHA{}): \textit{"[It] made it easier and faster for me but also more communication [was] needed from me."}
\\[3pt]


\indent P17 (\conAH{}): \textit{"This [condition] was bad for me since I felt my partner had an advantage and could align blocks more easily."}
\\[3pt]

\indent P19 (\conAH{}): \textit{"I felt unsure about whether the solution was correct and had to rely on verbal confirmation from partner."}



\subsubsection{Completion speed}

For task completion time, 17 participants thought themselves the fastest in the \conHH{} condition, 0 in the \conAA{} condition, 2 in the \conHA{} condition, 3 in the \conAH{} condition, and 2 participants marked unknown. In regard to the \conHH{} condition:
\\[3pt]

\indent P8: \textit{"AR instructions made the task easier for both people. Both people seeing the visual made it faster."}







\subsubsection{Communication}

When asked which scenario had the easiest communication between partners, 16 participants found it easiest to communicate in the \conHH{} condition, 5 in the \conAA{} condition, 2 in the \conHA{} condition, 0 in the \conAH{} condition, and 1 participant marked unknown. In regard to the \conHH{} condition, one participant remarked:
\\[3pt]

\indent P9: \textit{"When both team member see the same scenario, communication gets easier in general."}
\\[3pt]










When asked which scenario had the most difficult communication between partners, 2 participants found it difficult to communicate in the \conHH{} condition, 6 in the \conAA{} condition, 5 in the \conHA{} condition, 5 in the \conAH{} condition, and 6 participants marked no difficulties. In regard to the \conHA{} condition, one participant noted:
\\[3pt]

\indent P8: \textit{"I hadn't even noticed my partner was pointing at the paper instructions the entire time because I was looking down."}
\\[3pt]






When given the opportunity to provide freeform feedback, some participants remarked in regard to communication:
\\[3pt]



\indent P23: \textit{"Without having to look at the paper I felt faster when comparing shape sizes, therefore I ignored some of his suggestions."}








\subsubsection{Leadership}

When asked to provide optional freeform feedback in regard to how leadership roles were affected by the AR instructions, some participants stated:
\\[3pt]


\indent P8: \textit{"Whoever had the AR instructions tended to take charge during the task as it was much easier to visualize where pieces would fit. When we both had AR instructions it was a lot easier to be collaborative and equally contribute. When neither of us had AR instructions we could not complete the puzzle."}
\\[3pt]


\indent P14: \textit{"Having the AR instructions mostly determined who is in the leadership role."}










\subsubsection{Confidence}

When asked to provide optional freeform feedback in regard to how their confidence changed when having access to AR instructions, participants had this to say:
\\[3pt]



\indent P17: \textit{"I was more confident whenever I had AR instructions. I was even more confident when both of us had AR instructions."}
\\[3pt]

\indent P19 (\conHA{}): \textit{"Given the information asymmetry, I was able to contribute much better to the task than my partner."}
\\[3pt]

\indent P23: \textit{"When my partner had AR instructions and I didn't, I felt way more insecure about my guesses."}









\section{Discussion}


Regarding RQ1, our findings indicate that asymmetric AR has a strong effect on objective performance. Teams in the asymmetric collaboration conditions solved the puzzle significantly faster than teams in which neither participant had access to AR instructions. \textcolor{black}{This is line with prior findings on symmetrical benefits of AR overlays~\cite{FangCo2iAR, Sereno2022CollaborativeWorkARSurvey, JingEyeSee21}. This could be explained by our observation that participants who had access to AR took the lead in solving the task.}

Participants identified as more active in the symmetric baseline conditions (\conHH{} and \conAA{}) generally maintained their active role in asymmetric conditions when they themselves were given access to the AR instructions and, in some cases, became even more active, as reflected by an increased proportion of words spoken. However, when their partner was instead given access to the AR instructions, these previously more active participants exhibited a significant decrease in both the proportion of spoken words and the proportion of pieces placed. Correspondingly, the less active participant assumed a significantly more active role when granted access to the AR instructions, while the more active participant became less involved.

Although objective performance measures indicate that access to AR instructions improves task completion time, the results also suggest that asymmetric AR conditions promote the emergence of assumed roles within the collaboration. Specifically, the participant with access to the AR instructions tended to take on a more active role in the collaborative process, regardless of their activity level in the baseline conditions.


In regard to RQ2, our findings show that asymmetric AR usage has a strong effect on subjective task performance and behavior. Participants reported a strong effect of AR on communication across all conditions. In the symmetric baseline conditions, participants noted that access to AR altered communication primarily by facilitating alignment and coordination, which they found relatively easy. In the asymmetric conditions, participants found communication more challenging, with several noting that they sometimes ignored their partner’s input when they had access to the AR instructions and their partner did not. \textcolor{black}{Similarly, Wells et al. \cite{WellsCoLocatedMobileAR22} report strong effects for mobile AR in collaborative settings, where users in asymmetric conditions were forced to adopt different collaboration strategies.} 

Participants also reported that their role in the team was strongly influenced by the asymmetric conditions. Specifically, the participant with access to the AR instructions was often assumed to lead the task. Many participants explained that having the AR instructions made it easier to solve the puzzle, prompting them to take the lead when access was unequal. \textcolor{black}{Regenbrecht et al. \cite{RegenbrechtToSeeBeSeenEthics24} describe the emergence of “haves” and “have-nots” in the context of pervasive AR, highlighting potential inequalities in access and capability. Our findings are consistent with this perspective, as some participants ignored suggestions or gestures from participants without AR access, suggesting that asymmetric access to AR overlays may negatively affect perceived inclusion and define role dynamics in collaborative settings. We also found that participants who had access to AR in asymmetric conditions repositioned pieces that their partner placed to fit the outline, as opposed to utilizing the instructions as a reference and extending the assembly started by their partner. Some participants tried to bridge the spatial disconnect by showing the area in which they see the instructions, such as showing where a point on the instructions appeared for them on the table.}

Confidence was significantly higher in all conditions with AR access compared to the conditions with no AR. Participants reported the lowest confidence in the no-AR condition (\conAA{}), while confidence was significantly higher in the self only AR (\conHA{}), and shared AR (\conHH{}) conditions. However, no significant differences were found between the \textcolor{black}{asymmetric conditions, indicating that confidence was primarily influenced by the availability of AR for the participant, rather than their partner's access.} By showing an outline on the table, AR likely provided an instantaneous verification of a piece fitting correctly into the puzzle. This coincides with reduced mental demand on participants resulting in improved confidence.





Perceived workload and difficulty were strongly affected by the availability of AR instructions as well as which participant had access. The \conAA{} condition, where neither participant had AR access, was consistently associated with higher mental demand, greater effort, lower perceived performance, and increased frustration compared to the conditions where at least one participant had AR access. 
Participants preferred equal AR access over all other conditions, as they felt it was easiest to work and collaborate. \textcolor{black}{Perena et al. \cite{TharushikaPervasiveARPublic24} found that in the context of pervasive AR, asymmetric AR access leads to a sense of information envy, which can negatively affect communication between participants by limiting the establishment of common ground due to unequal access to information. Similarly, in our findings we see that} 
unequal access to AR led to difficulties in communication and collaboration, likely because participants were given the same role and the task did not have a clear performance order. If a leader was defined beforehand or in a more structured task, e.g., assembly, the collaboration hurdle would likely be lower as participants can focus more on the task and their role in it.


In regard to RQ3, our findings show that asymmetric AR has a strong effect on gaze behavior. Participants' gaze patterns shifted dramatically when they had access to the AR instructions. Focusing nearly the entire solution time looking down at the workspace with the embedded AR information as opposed to paper instructions positioned on the wall next to the workspace. \textcolor{black}{Duan et al. \cite{DuanSaliency22} reported a similar finding, with participants’ gaze being affected by the presence of AR content.} This makes sense, as the outline of the puzzle being visible in the workspace means participants did not need to reference the paper instructions. This gaze behavior is further supported by participants' subjective feedback. Finding the paper instructions less useful and helpful when having access to the AR instructions. Participants also reported being so focused on the workspace they didn't notice gestures from their partner when they were in the asymmetric conditions. This is in line with that of Rikimoto et al.~\cite{rekimoto} who found that participants focused onto augmentations on handheld devices during collaborative tasks.

Overall, these findings highlight that AR not only improves objective performance but also reduces subjective workload and task difficulty, contributing to a more satisfying collaborative experience. While some of these benefits can be achieved with a single AR device in an asymmetric scenario, this setup is not ideal for collaboration. Participants reported that unequal access strongly affected their sense of contribution, with those without AR often feeling sidelined or less engaged in the task.

\section{Recommendations}

Asymmetric AR usage presents unique challenges for co-located collaboration. Having strong effects on user interaction and behavior. While asymmetric usage did increase performance, it should be avoided for scenarios where task performance is not critical and equitable collaboration is the goal. If this is unavoidable, we recommend the following guidelines.

\textbf{Decide who will have access to the AR device.} Access to AR content strongly influenced participant behavior, largely shaping who took the lead on the task. Deciding who will have access and what the roles will be is critical for a successful collaboration.

\textbf{Define clear collaborative roles.} Asymmetric AR access can lead to collaborators defining roles based on AR access. Leaving participants without AR access feeling left out and not involved or engaged. Defining clear roles for collaborators (e.g., instruction provider and assembler) can help structure the interaction, maintain engagement from both participants, and support more balanced collaboration.

\textbf{Design with visual anchoring in mind.} We observed that AR users often focused on the task, ignoring input from their partner. Cues when the partner is seeking attention or visualization methods that shift attention from the workspace to the partner could help mitigate this problem.

\textbf{Encourage active communication of AR information.} Participant feedback indicated that collaborators without access to AR instructions often relied on the AR user for leadership and guidance. Actively communicating with the non-AR participant about what content is being displayed and where, or sharing a visual representation through a secondary display, may help reduce feelings of inequality and mitigate feelings of reduced involvement and engagement from the non-AR collaborator.

\section{Limitations}

Our findings have several limitations. The first limitation is that participants were recruited from our local university and, as such, do not represent the greater population. We were also unable to balance the gender of participants.

Another limitation is how we identified the “active” participant. This was done by analyzing who placed a higher percentage of pieces and contributed a higher proportion of the total communication in the symmetric baseline conditions (\conAA{}, \conHH{}). A leadership evaluation could enhance this analysis, as knowing which participant showed a more natural tendency towards leadership in a collaborative environment could be beneficial in understanding how these dynamics change in the asymmetric conditions. This would allow a deeper analysis of role changes and behavior as opposed to categorizing roles based solely on task activity.

The task design may also have an effect on gaze behavior. A timed, difficult task forced participants to focus completely on the puzzle-solving process, focusing almost entirely on the workspace, instructions, or pieces. Participants rarely stopped to look at each other and communicate or discuss solutions like we anticipated. A slower, more communication-focused task may show interesting results in how people's gaze patterns and communications change in asymmetric collaboration scenarios. This likely removed any effects the headset choice had on the participants' willingness to look at each other. 

Finally, the task was mainly mentally collaborative. Being a puzzle task, the participants did not have any complex mechanical or spatial actions they needed to perform. With collaboration being limited to a tabletop area with flat pieces to work with. This allowed for no complex spatial or physical interactions between participants. The provided AR instructions were also two-dimensional and did not demonstrate the benefits three-dimensional instructions could convey. As such, this task may not capture more complex collaboration scenarios where participant movement and physical interaction are necessary to complete the task.

\section{Conclusions and future work}

In this work we investigated how asymmetric AR access affects co-located collaboration during a puzzle-solving task. We conducted a study with 12 dyads, showing that AR access, even in asymmetric conditions, improves task performance while decreasing mental demand and effort. While participants with no AR access experienced higher levels of frustration and diminished confidence. While AR access provided some benefits, even in asymmetric cases, unequal access strongly shaped participant behavior and their collaboration within the team. Participants with AR tended to take a more active role, while those without often felt less involved and less engaged. This role definition has strong effects on communication, leadership, and team dynamics. With active participants taking a more reserved role, placing fewer pieces, and speaking less when their partner was given sole AR access. These findings demonstrate that while asymmetric AR usage can be an effective tool to improve performance, it should be utilized with caution as it has a strong effect on how users interact and collaborate.

While this study focused on a flat puzzle in a small defined workspace, real-world collaboration is often larger scale, more spatially complex, and requires more challenging mechanical actions. AR has the potential to visualize complex three-dimensional instructions that could greatly assist in such scenarios. In the future a collaborative task designed to have participants collaborate in a larger, more complex environment, performing more mechanically difficult actions, would allow a deeper understanding of the role AR can play in asymmetric collaboration. This will allow future researchers to investigate how roles, communication, and spatial interactions change in a more complex scenario. This can inform future designs of AR systems for collaboration that enhance the experience for both the AR user and those they are working with.

\section*{Acknowledgments}
The authors wish to thank all participants in our study. This work was supported in part by a grant from Snap Inc. Project Aria Gen 1 glasses were a grant to Alexander Plopski by Meta Inc. Nano-Banana 2 was used to stylize Figure~\ref{fig:conditions}. This work is currently under review at IEEE Transactions on Visualization and Computer Graphics (TVCG), having been submitted on June 4, 2026.



%
\bibliographystyle{IEEEtran}
\bibliography{template}


 


\begin{IEEEbiography}[{\includegraphics[width=1in,height=1.25in,clip,keepaspectratio]{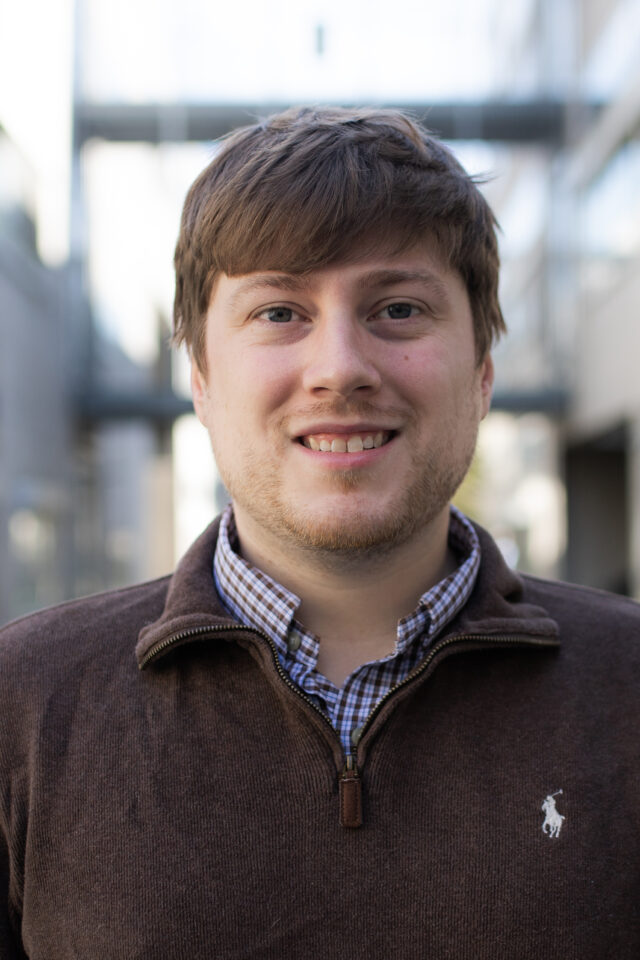}}]{Michael Anderson}
 received his bachelor’s degree in Computer Engineering (2017) and his master’s degree in Human-Computer Interaction (2023) from Iowa State University. He is currently a doctoral candidate at the Institute of Visual Computing at Graz University of Technology. His research interests include augmented reality, human-computer interaction, and social computing. Contact him at michael.anderson@tugraz.at
\end{IEEEbiography}

\begin{IEEEbiography}[{\includegraphics[width=1in,height=1.25in,clip,keepaspectratio]{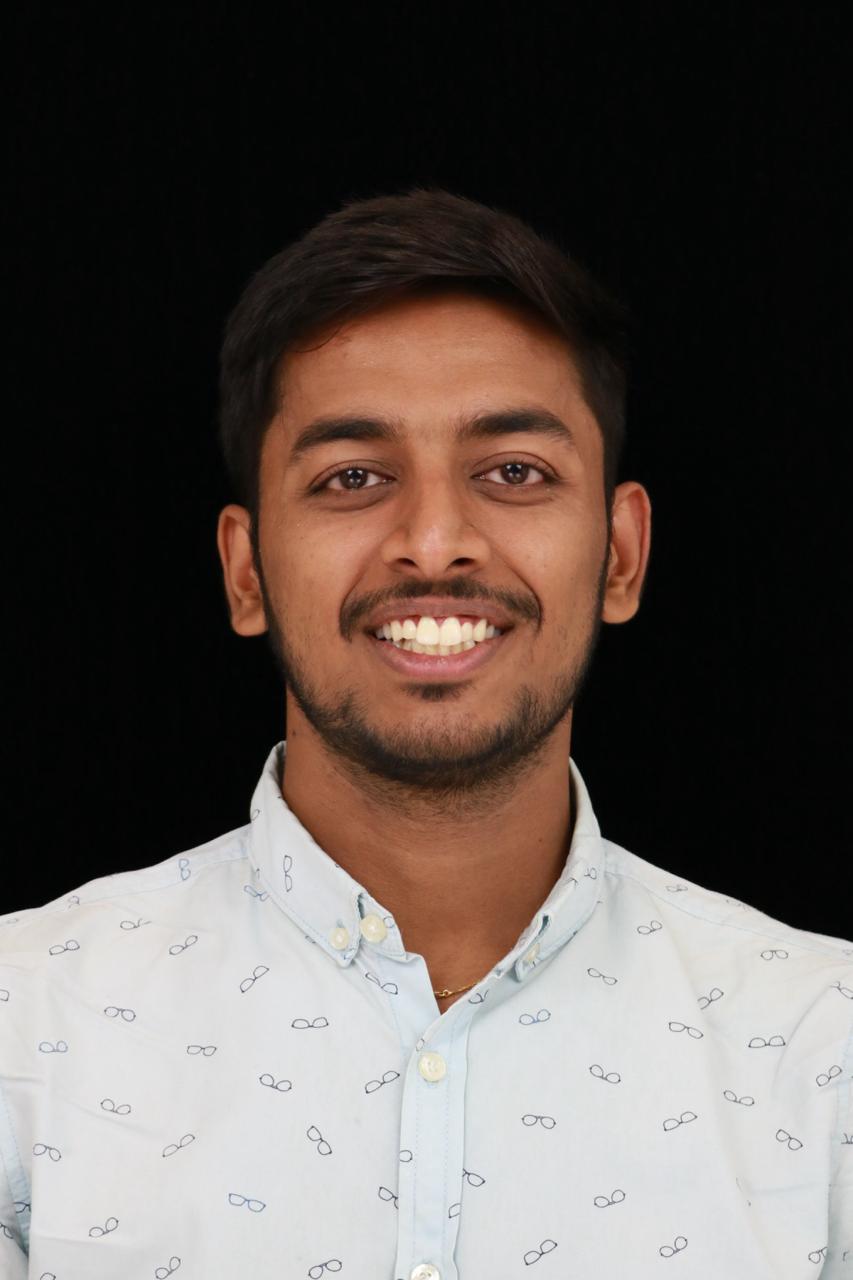}}]{Rajas Kejriwal}
received his B.Eng. degree from BITS Pilani (2020) and his M.Sc. from Graz University of Technology (2025). His research interests include human-computer interaction, augmented reality, and software development. He is currently seeking industry/research positions in these areas.
\end{IEEEbiography}

\begin{IEEEbiography}[{\includegraphics[width=1in,height=1.25in,clip,keepaspectratio]{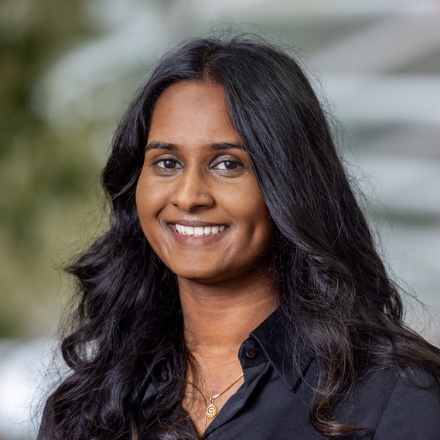}}]{Nelusa Pathmanathan}
is a doctoral researcher at the University of Stuttgart, 70569, Stuttgart, Germany. Her research focuses on the visualization of spatio-temporal data recorded in 3-D environments, situated visualization, eyetracking, and human-computer interaction. Contact her at nelusa.pathmanathan@visus.uni-stuttgart.de.
\end{IEEEbiography}

\begin{IEEEbiography}[{\includegraphics[width=1in,height=1.25in,clip,keepaspectratio]{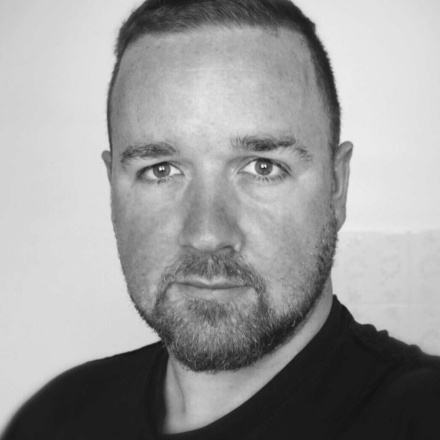}}]{Kuno Kurzhals}
is a junior research group lead at the University of Stuttgart, Germany. His research interests include the visualization of spatiotemporal data from sources such as eye tracking, video, and augmented reality. Contact him at kuno.kurzhals@visus.uni-stuttgart.de
\end{IEEEbiography}

\begin{IEEEbiography}[{\includegraphics[width=1in,height=1.25in,clip,keepaspectratio]{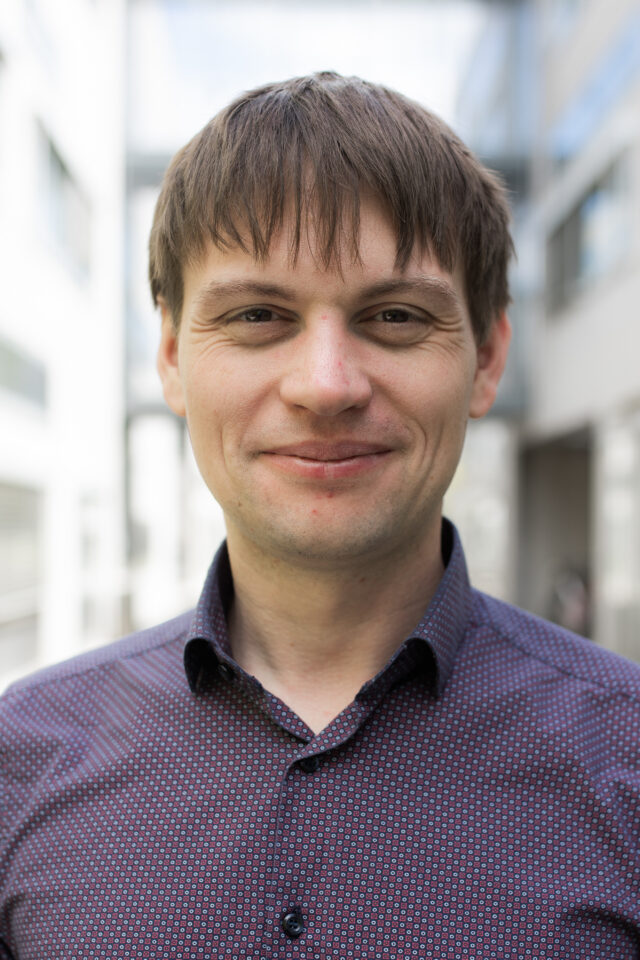}}]{Alexander Plopski} received the PhD degree in information science and technology from Osaka University, Japan, in 2016. After working with the Nara Institute of Science and Technology and the University of Otago, he joined TU Graz in 2022 as an assistant professor. His research interests include computer vision, eye tracking, and augmented, mixed, and virtual reality.
\end{IEEEbiography}



\vfill

\end{document}